\documentclass[aps,prd,reprint,preprintnumbers,superscriptaddress,showpacs,twocolumn]{revtex4-1}
\usepackage{latexsym,graphicx,amssymb,amsmath,mathrsfs,amsfonts}
\usepackage{setspace,bm}
\usepackage[breaklinks, colorlinks=true, pdfstartview=FitV, linkcolor=red, citecolor=blue, urlcolor=blue]{hyperref}
\usepackage[usenames]{color}
\usepackage{epstopdf}
\usepackage{mathtools}
\usepackage{comment}
\usepackage{braket}
\usepackage{CJKutf8}
\usepackage{physics}
\usepackage{slashed}
\usepackage{bbold}
\usepackage{tikz}
\usetikzlibrary{shapes.geometric,arrows,calc}
\usetikzlibrary{arrows.meta}
\graphicspath{{figures/}}

\begin{document}
\title{Information geometry of density-matrix eigenspace dynamics}
\author{Kouji Kashiwa}
\email[]{kashiwa@fit.ac.jp}
\affiliation{Department of Computer Science and Engineering, Faculty of Information Engineering, Fukuoka Institute of Technology, Fukuoka 811-0295, Japan}
\author{Hidefumi Matsuda}
\email{da.matsu.00.bbb.kobe@gmail.com}
\affiliation{Zhejiang Institute of Modern Physics, Department of Physics, Zhejiang University, Hangzhou, 310027, China}
\begin{abstract}
The quantum Fisher information (QFI) metric, with real time included as a coordinate of the information manifold, quantifies changes in quantum states induced by time evolution.
However, how this local geometric information relates to structural changes in quantum states over finite time intervals remains unclear.
The QFI metric admits a natural spectral representation in terms of density-matrix eigenvalues and eigenspaces.
This representation shows that the metric captures infinitesimal changes in the eigenvalues and components of eigenvector variations along other eigenspaces.
We examine whether such a metric captures structural changes over a finite time, such as the return of the eigenvectors to their initial directions and their spreading over the initial basis.
As a test case, we consider quenches from a thermal state in a transverse-field Ising chain, where a next-nearest-neighbor coupling breaks integrability.
While the geometric quantities examined here do not follow the time dependence of the return and spreading, we find that, across quenches with different coupling strengths, the squared speed of the state evolution and the averaged alignments between different directions on the information manifold correlate strongly with the averaged return and spreading at late times.
\end{abstract}

\maketitle

\section{Introduction}
\label{sec:introduction}
Information geometry provides a useful framework for quantifying the distinguishability between quantum states~\cite{Wootters:1981ki,Braunstein:1994zz,Helstrom:1969fri}.
The quantum Fisher information (QFI) metric defines a natural Riemannian geometry on the manifold of density matrices~\cite{Braunstein:1994zz,Liu:2019xfr} and has been widely applied to quantum phase transitions and non-equilibrium dynamics~\cite{Zanardi:2006mgo,Venuti:2007izd,Gu:2008dyh,Pappalardi:2017biv,Liu:2019xfr}.
More recently, studies have incorporated real time as a coordinate of the information manifold to quantify quantum state changes induced by time evolution and their relation to those induced by parameter variations using the QFI metric~\cite{Diaz:2025fjb,Tang:2026xap,Wani:2026pjj}.
In our previous study~\cite{Kashiwa:2026pqt}, we also examined quench dynamics on a manifold including time and a model parameter, using the transverse-field Ising chain as an example.
Despite these efforts, how the QFI metric with real time included as a coordinate reflects changes in the structure of quantum states during time evolution is not yet fully understood.

To clarify how changes in the structure of quantum states are encoded in the QFI metric, we focus on the spectral representation of the density matrix, which characterizes a quantum state by its eigenvalues and eigenspaces~\cite{Nielsen:2012yss}.
For a density matrix written as \(\varrho=\sum_n\lambda_n|\phi_n\rangle\langle\phi_n|\), the QFI metric takes the form~\cite{Hubner:2002wza,Liu:2019xfr}
\begin{align}
    g_{\mu\nu}
    &= 2 \sum_{m,n:\,\lambda_m+\lambda_n>0}
       \frac{\operatorname{Re}\!\left[
             \langle\phi_m|\partial_\mu\varrho|\phi_n\rangle
             \langle\phi_n|\partial_\nu\varrho|\phi_m\rangle
            \right]}
            {\lambda_m+\lambda_n},
\end{align}
as discussed below.
Here, \(\lambda_n\) and \(|\phi_n\rangle\) are the eigenvalues and orthonormal eigenvectors of the density matrix, and \(\mu,\nu\) label the coordinates of the information manifold, including real time.
Under infinitesimal coordinate variations, the diagonal matrix elements \(\langle\phi_n|\partial_\mu\varrho|\phi_n\rangle\) represent changes in the eigenvalues, while the off-diagonal elements \(\langle\phi_m|\partial_\mu\varrho|\phi_n\rangle\) describe how the eigenvectors rotate toward other eigenspaces.
For unitary time evolution, the eigenvalues of the density matrix remain unchanged, and the time component of the QFI metric is therefore determined entirely by the dynamics of its eigenspaces.

In this work, we investigate how the QFI metric, with real time included as a coordinate, reflects the dynamics of density-matrix eigenspaces. We consider quenches from an initial Gibbs state in a one-dimensional transverse-field Ising chain, treating the Hamiltonian parameters, inverse temperature, and real time ($t$) as coordinates of the information manifold.
We numerically analyze correlations between geometric quantities and measures of eigenspace return and spreading~\cite{Schumacher:1995nrx,Flambaum:2001jm} to examine whether the geometric quantities capture these features.
Whereas the QFI metric is determined by infinitesimal changes of the state at each point of the information manifold, these measures are defined through overlaps with the initial eigenbasis and quantify changes accumulated over a finite time.

\section{QFI metric and eigenspace dynamics}
\label{sec:formulation}
In this section, we specify the model and initial state, define the QFI metric and geometric quantities, and then introduce measures of eigenspace return and spreading for comparison.

\subsection{Model and initial state}
\label{sec:model_initial_state}
As a minimal model, we consider the non-integrable extension
of the one-dimensional transverse-field Ising chain~\cite{Pfeuty:1970qrn,pfeuty1971ising,Sachdev:2011fcc},
under open boundary conditions,
\begin{align}
    H &= - J \sum_{i=1}^{L-1} \sigma_i^z \sigma_{i+1}^z
         - h \sum_{i=1}^{L}\sigma_i^x
         - \gamma \sum_{i=1}^{L-2} \sigma_i^z \sigma_{i+2}^z,
\end{align}
where $\sigma_i^\alpha$ $(\alpha=x,z)$ are the Pauli matrices acting on the spin at site $i$, $L$ denotes the number of spins, $J$ is the nearest-neighbor coupling, $h$ denotes the strength of the transverse field, and the parameter $\gamma$ controls the strength of the integrability-breaking perturbation.
The limit $\gamma=0$ reproduces the conventional transverse-field Ising chain, while finite $\gamma$ generally leads to non-integrable many-body dynamics~\cite{PhysRevB.90.125106}.
In this study, energies are measured in units of $J$.
Therefore, the Hamiltonian parameters are expressed as the dimensionless ratios $h/J$ and $\gamma/J$, while time is measured in units of $1/J$.
We set $J=1$ in this study.
In the following, we simply denote these dimensionless quantities by $h$, $\gamma$, and $t$, respectively.

The initial state is prepared as a thermal density matrix
\begin{align}
    \varrho_0 &=
    \frac{e^{-\beta H(h_i,\gamma_i)}}{{\cal Z}_0},
\end{align}
where $\beta$ denotes the inverse temperature, $h_i$ and $\gamma_i$ are the initial values of $h$ and $\gamma$ before a quantum quench, and ${\cal Z}_{0}$ denotes the partition function at the initial time $t=0$ determined as
\begin{align}
    {\cal Z}_0
    &= \mathrm{Tr}\, e^{-\beta H(h_i,\gamma_i)}.
\end{align}

After a quantum quench, the density matrix evolves according to
\begin{align}
\varrho(h,\gamma,\beta,t)
    &= U(h,\gamma,t)\,\varrho_0\,U^\dagger(h,\gamma,t),
\end{align}
with
\begin{align}
    U(h,\gamma,t) &= e^{-iH(h,\gamma)t}.
\end{align}
Since evolution is unitary, the density matrix evolves through a similarity transformation.
Consequently, its eigenvalues remain unchanged, whereas the eigenvectors evolve in $t$.

\subsection{Information-geometric framework}
We investigate geometric observables derived from the quantum Fisher information (QFI) metric on the extended mixed-state information manifold.
Detailed definitions and geometric interpretations of these observables are shown in Ref.~\cite{Kashiwa:2026pqt}.

We define the extended information manifold
\begin{align}
    \mathcal{M} &= \left\{ \varrho(h,\gamma,\beta,t) \right\},
\end{align}
whose coordinates are $x^\mu=(h,\gamma,\beta,t)$. In this formulation, $h$, $\gamma$, $\beta$, and $t$ are treated on an equal footing as coordinates of a mixed-state information manifold.
Here, $h$ and $\gamma$ are Hamiltonian parameters, $\beta$ is the initial inverse temperature, and $t$ is real time.

To characterize the geometry of the information manifold, we employ the quantum Fisher information (QFI) metric based on the symmetric logarithmic derivative (SLD).
The SLD associated with each coordinate is a Hermitian operator $L_\mu$ satisfying~\cite{Helstrom:1967ldp,Helstrom:1969fri,Liu:2019xfr}
\begin{align}
    \partial_\mu \varrho_\gamma
    &= \frac{1}{2} \left( \varrho_\gamma L_\mu + L_\mu \varrho_\gamma \right).
\end{align}
This definition provides a Hermitian generalization of the classical logarithmic derivative to mixed quantum states.
The QFI metric tensor is given by
\begin{align}
    g_{\mu\nu}
    &= \frac{1}{2} {\rm Tr} \Big[ \varrho_\gamma \left( L_\mu L_\nu + L_\nu L_\mu \right) \Big].\label{Eq:SLD}
\end{align}

We consider the spectral decomposition of the time-evolved density matrix:
\begin{align}
    \varrho_\gamma(t) &= \sum_n \lambda_n \ket{\phi_n^\gamma(t)} \bra{\phi_n^\gamma(t)},
\end{align}
where the eigenvalues $\lambda_n$ are determined by the initial thermal state.
We fix the eigenvector labels by propagating the same initial basis for every final coupling, $\ket{\phi_n^\gamma(t)}=U(h,\gamma,t)\ket{\phi_n(0)}$, with $\varrho_0\ket{\phi_n(0)}=\lambda_n\ket{\phi_n(0)}$.
The subscript and superscript $\gamma$ emphasize the dependence on this parameter; the dependence on $h$ and $\beta$ is suppressed in this notation.
In the eigenbasis of $\varrho_\gamma$, the metric is expressed in the spectral representation~\cite{Hubner:2002wza,Liu:2019xfr}
\begin{align}
    g_{\mu\nu} &= 2 \sum_{m,n}
    \frac{ \mathrm{Re} [
        \langle \phi_m^\gamma | \partial_\mu \varrho_\gamma | \phi_n^\gamma \rangle
        \langle \phi_n^\gamma | \partial_\nu \varrho_\gamma | \phi_m^\gamma \rangle ]
    }{\lambda_m+\lambda_n}.
    \label{eq:qfi_spectral}
\end{align}
Note that contributions with $\lambda_m + \lambda_n = 0$ are omitted according to the usual definition. The spectral representation (\ref{eq:qfi_spectral}) clarifies the relation between the QFI metric and the density-matrix eigenspace dynamics.
In particular, for the time coordinate, the matrix elements in the propagated basis are $\langle\phi_m^\gamma|\partial_t\varrho_\gamma|\phi_n^\gamma\rangle=-i(\lambda_n-\lambda_m)\langle\phi_m^\gamma|H|\phi_n^\gamma\rangle$, so only matrix elements between distinct eigenspaces are nonzero.

\subsection{Geometric observables}
For the coordinates $x^\mu$, the QFI metric takes the form
\begin{align}
    g_{\mu\nu}
    &=
    \begin{pmatrix}
        g_{hh}       & g_{h\gamma}      & g_{h\beta}      & g_{ht}\\
        g_{\gamma h} & g_{\gamma\gamma} & g_{\gamma\beta} & g_{\gamma t}\\
        g_{\beta h}  & g_{\beta\gamma}  & g_{\beta\beta}  & g_{\beta t}\\
        g_{th}       & g_{t\gamma}      & g_{t\beta}      & g_{tt}
    \end{pmatrix}.
\end{align}
We introduce the four-dimensional metric-volume density (MVD) as
\begin{align}
    D_{\rm MV}
    = \sqrt{\det g_{\mu\nu}},
\end{align}
This quantity measures the local information-geometric volume generated by the four tangent directions.
Here, the tangent directions refer to the state changes $\partial_\mu\varrho$ generated by the coordinates $x^\mu$.
Since the QFI metric is positive semidefinite, it induces a bilinear form on the tangent space of the information manifold as
\begin{align}
    \langle X,Y\rangle_g &= g_{\mu\nu} X^\mu Y^\nu .
\end{align}
Applying the Cauchy--Schwarz inequality to the coordinate basis vectors $e_\mu=\partial_\mu$ and $e_\nu=\partial_\nu$ gives
\begin{align}
    |g_{\mu\nu}|^2
    &= |\langle e_\mu,e_\nu\rangle_g|^2
       \le \langle e_\mu,e_\mu\rangle_g \langle e_\nu,e_\nu\rangle_g
     = g_{\mu\mu}g_{\nu\nu},
\end{align}
where, the diagonal metric components are non-negative, $g_{\mu\mu}\ge0$.

To quantify the alignment of the tangent directions independently of their scales, we define the alignment coefficient following Ref.~\cite{Kashiwa:2026pqt},
\begin{align}
    \rho_{\mu\nu} &= \frac{g_{\mu\nu}}{\sqrt{g_{\mu\mu}g_{\nu\nu}}}.
    \label{eq:alignment}
\end{align}
The values $\rho_{\mu\nu}=1$ and $\rho_{\mu\nu}=-1$ correspond to tangent directions that are parallel and antiparallel, respectively.
The value $\rho_{\mu\nu}=0$ corresponds to orthogonal tangent directions.
While the alignment coefficients describe the relative orientation of each pair of tangent directions, we introduce the normalized MVD to quantify the geometric independence of the four tangent directions,
\begin{align}
    \widetilde D_{\rm MV}
    &\equiv \sqrt{\det \rho_{\mu\nu}}.
\end{align}
The normalized MVD satisfies $0 \le \widetilde D_{\rm MV} \le 1$.
Geometrically, the normalized MVD represents the volume spanned by the four normalized tangent directions in the QFI metric.
When the four tangent directions are mutually orthogonal, $\rho_{\mu\nu}=0$ for $\mu\ne\nu$.
Since $\rho_{\mu\mu}=1$, the matrix $\rho_{\mu\nu}$ is the identity matrix. 
Therefore,
\begin{align}
    \widetilde D_{\rm MV}
    &= \sqrt{\det \rho_{\mu\nu}}
     = 1.
\end{align}
When the four tangent directions are linearly dependent, $\det g_{\mu\nu}=0$. Consequently,
\begin{align}
    \widetilde D_{\rm MV}
    &= \sqrt{\det \rho_{\mu\nu}}
     = \sqrt{
       \frac{\det g_{\mu\nu}}
            {g_{hh}g_{\gamma\gamma}g_{\beta\beta}g_{tt}}
       }
     = 0.
 \label{eq:normalized_volume_zero}
\end{align}

\subsection{Eigenspace return and spreading}
We characterize the eigenspace dynamics of the time-evolved density matrix through overlaps between individual eigenvectors, focusing first on the nondegenerate case.
The generalization to degenerate eigenspaces using projection operators is discussed in Appendix~\ref{sec:EP}.

We define the density-matrix eigenvector overlap matrix
\begin{align}
    M_{mn}^{(\varrho)}(\gamma,t)
    &= \left| \braket{\phi_m^\gamma(0)}{\phi_n^\gamma(t)} \right|^2.
    \label{eq:overlap_matrix}
\end{align}
This matrix quantifies how the eigenvectors of the density matrix are redistributed in Hilbert space during the post-quench dynamics.

To characterize eigenspace return, we introduce the weighted eigenspace fidelity $F_\varrho$,
\begin{align}
    F_\varrho(\gamma,t) &= \sum_n \lambda_n M_{nn}^{(\varrho)}(\gamma,t),
\end{align}
which quantifies the survival of the initial eigenspace structure during real-time evolution. It is the ensemble-averaged fidelity under unitary evolution, with the initial eigenstates weighted by $\lambda_n$~\cite{Schumacher:1995nrx}.
When the eigenvectors remain close to their initial directions, $F_\varrho$ stays large.
A decrease in $F_\varrho$ indicates a reduction in the overlap between the evolved eigenvectors and their corresponding initial eigenvectors.

To characterize eigenspace spreading, we define the eigenspace entropy $S_{\varrho}^{\rm eig}$ as
\begin{align}
    S_{\varrho}^{\rm eig}(\gamma,t)
    &= \sum_n \lambda_n \left[ -\sum_m M_{mn}^{(\varrho)}(\gamma,t) \ln M_{mn}^{(\varrho)}(\gamma,t) \right].
\end{align}
For fixed $n$, the column $\{M_{mn}^{(\varrho)}\}_m$ is the probability distribution of the evolved vector $\ket{\phi_n^\gamma(t)}$ in the initial basis: completeness gives $\sum_m M_{mn}^{(\varrho)}=1$.
The Shannon entropy of each column~\cite{Shannon:1948dpw} measures the spreading of the corresponding eigenvector over the initial basis~\cite{Yonezawa1980}.
Thus $S_\varrho^{\rm eig}$ averages the column Shannon entropies with the initial Gibbs weights.
The normalized entropy $\widetilde{S}_{\varrho}^{\rm eig}$ is then defined by
\begin{align}
    \widetilde S_{\varrho}^{\rm eig}(\gamma,t)
    = \frac{S_{\varrho}^{\rm eig}(\gamma,t)}{\ln D},
\end{align}
where $D=2^L$ is the dimension of the Hilbert space.
We also introduce the corresponding normalized mixing measure
\begin{align}
    M_{\varrho}(\gamma,t)
    &= \frac{\exp\!\left[S_{\varrho}^{\rm eig}(\gamma,t)\right]-1}{D-1}.
\end{align}
The quantity $\exp(S_{\varrho}^{\rm eig})$ measures the
effective number of initial eigenbasis states over which
the time-evolved eigenvectors are spread, in the sense of the geometric mean of the effective numbers for the individual eigenvectors~\cite{Izrailev:1990elx} weighted by the initial Gibbs weights.
The normalized mixing measure $M_\varrho$ rescales this quantity so that it varies from $0$ for a perfectly preserved eigenspace to $1$ for a maximal redistribution.

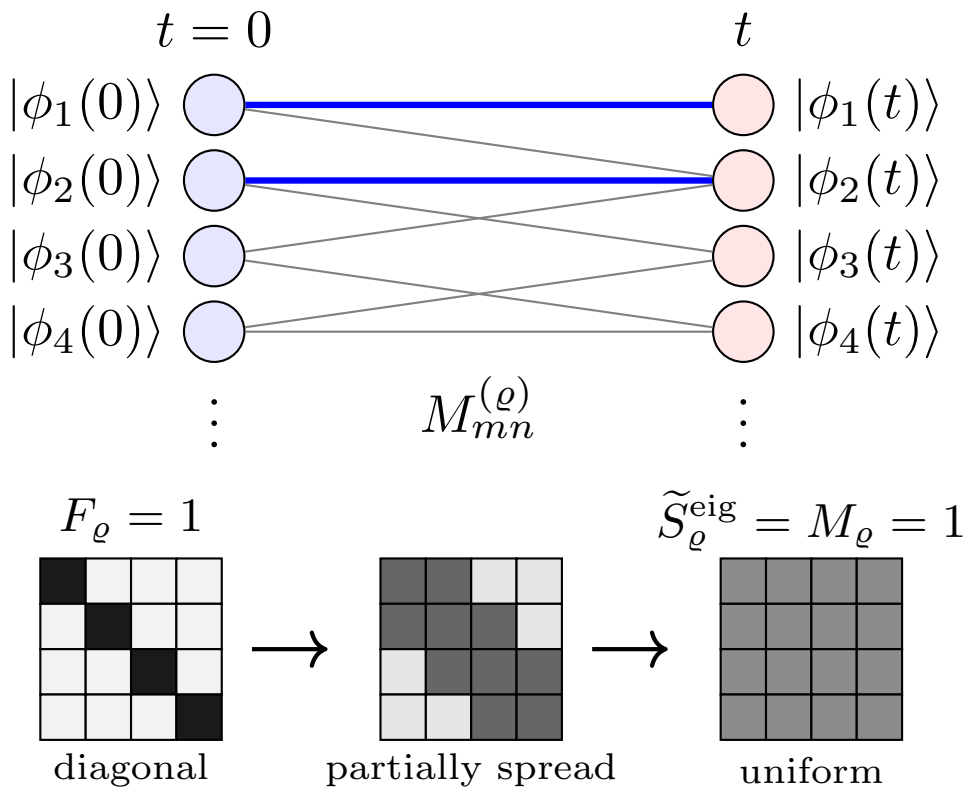
\begin{figure}[t]
\begin{tikzpicture}[scale=0.5]
\path[use as bounding box] (-1,-7) rectangle (15,5);
\node at ( 3, 4.0) {$t=0$};
\node at (10, 4.0) {$t$};

\foreach \y/\n in {3/1,2/2,1/3,0/4}{
    \node[circle,draw,fill=blue!10, minimum size=4mm]
        (L\n) at (3,\y) {};
    \node[left=2mm] at (L\n) {$|\phi_{\n}(0)\rangle$};
    \node[circle,draw,fill=red!10, minimum size=4mm]
        (R\n) at (10,\y) {};
    \node[right=2mm] at (R\n) {$|\phi_{\n}(t)\rangle$};
}

\draw[line width=1.2pt,blue] (L1)--(R1);
\draw[line width=1.2pt,blue] (L2)--(R2);
\draw[gray] (L1)--(R2);
\draw[gray] (L2)--(R3);
\draw[gray] (L3)--(R2);
\draw[gray] (L3)--(R4);
\draw[gray] (L4)--(R3);
\draw[gray] (L4)--(R4);

\node at ( 3,-1.0) {$\vdots$};
\node at (10,-1.0) {$\vdots$};
\node at (6.5,-1.0) {$M^{(\varrho)}_{mn}$};

\begin{scope}[xshift=2cm]
    \begin{scope}[shift={(-1.3,-5.0)}]
        \node at (1.2,2.5) {\small $F_{\varrho}=1$};
        \foreach \i in {0,1,2,3}{
            \foreach \j in {0,1,2,3}{
                \pgfmathsetmacro{\val}{
                    ifthenelse(\i==\j,90,5)
                }
                \fill[black!\val]
                    (0.6*\j,1.4-0.6*\i)
                    rectangle +(0.6,0.6);
                \draw
                    (0.6*\j,1.4-0.6*\i)
                    rectangle +(0.6,0.6);
            }
        }
        \node at (1.2,-0.8) {\scriptsize diagonal};
    \end{scope}

    \begin{scope}[shift={(3.2,-5.0)}]
        \foreach \i in {0,1,2,3}{
            \foreach \j in {0,1,2,3}{
                \pgfmathsetmacro{\val}{
                    ifthenelse(abs(\i-\j)<=1,60,10)
                }
                \fill[black!\val]
                    (0.6*\j,1.4-0.6*\i)
                    rectangle +(0.6,0.6);
                \draw
                    (0.6*\j,1.4-0.6*\i)
                    rectangle +(0.6,0.6);
            }
        }
        \node at (1.2,-0.8) {\scriptsize partially spread};
    \end{scope}

    \begin{scope}[shift={(7.7,-5.0)}]
        \node at (1.2,2.5)
            {\small $\widetilde S^{\rm eig}_{\varrho}
                     =M_{\varrho}=1$};
        \foreach \i in {0,1,2,3}{
            \foreach \j in {0,1,2,3}{
                \fill[black!45]
                    (0.6*\j,1.4-0.6*\i)
                    rectangle +(0.6,0.6);
                \draw
                    (0.6*\j,1.4-0.6*\i)
                    rectangle +(0.6,0.6);
            }
        }
        \node at (1.2,-0.8) {\scriptsize uniform};
    \end{scope}

    \draw[->,thick] (1.5,-4.2)--(2.5,-4.2);
    \draw[->,thick] (6.0,-4.2)--(7.0,-4.2);
\end{scope}
\end{tikzpicture}
\caption{
Schematic illustration of the density-matrix eigenspace quantities.
The upper panel shows the overlap matrix $M_{mn}^{(\varrho)}=|\langle\phi_m(0)|\phi_n(t)\rangle|^2$, which quantifies the redistribution of density-matrix eigenvectors during time evolution.
The lower panels illustrate overlap patterns ranging from concentration on the diagonal (left), through partial spreading (middle), to a uniform distribution (right).
The diagonal pattern gives $F_\varrho=1$ and $\widetilde S_{\varrho}^{\rm eig}=M_\varrho=0$, whereas the uniform pattern gives $\widetilde S_{\varrho}^{\rm eig}=M_\varrho=1$.}
\label{fig:FMS_si}
\end{figure}

The quantities $F_\varrho$, $\widetilde S_{\varrho}^{\rm eig}$, and $M_\varrho$ characterize the persistence, spreading, and effective mixing of the density-matrix eigenspace, respectively.
A schematic illustration of the redistribution, fidelity, and mixing quantities is shown in Fig.~\ref{fig:FMS_si}.
The upper panel shows overlaps between the initial and time-evolved eigenvectors, while the lower panels illustrate different patterns of the overlap matrix.
A pattern concentrated on the diagonal gives a large $F_\varrho$, indicating that the evolved eigenvectors remain close to their respective initial directions.
As the entries in each column become more evenly distributed over the initial basis, both $\widetilde S_{\varrho}^{\rm eig}$ and $M_\varrho$ increase, reaching unity when every column is uniform.

\section{Numerical results}
\label{sec:numerical_results}
In this section, we investigate how the geometric observables derived from the QFI metric reflect the return and spreading of the density-matrix eigenspace.
We first examine the time evolution of the geometric observables and of the quantities that characterize the eigenspace return and spreading.
We then compare their late-time averages across $\gamma$ and examine their correlations. 

For numerical calculations, we set the nearest-neighbor coupling constant to $J=1$ and employ the parameter set $h=1.0$, $h_i=0.2$, $\gamma_i=0$, and $\beta=2.0$.
The number of spins is set to $L=10$.
The integrability-breaking parameter is varied in the range
\begin{align}
    0.01 \le \gamma \le 1.0,
\end{align}
using $21$ spaced points, while the $t$ evolution is evaluated over
\begin{align}
    0 \le t \le 4,
\end{align}
with $81$ grid points. The derivatives with respect to $h$, $\gamma$, and $\beta$ are evaluated using a central finite-difference scheme, while the time derivative is evaluated analytically as $\partial_t \varrho = -i[H,\varrho]$, which follows directly from the unitary evolution.
In the present calculations, the diagonal metric components are positive for $t>0$. 
At $t=0$, $g_{hh}=g_{\gamma\gamma}=0$ because the initial state does not depend on the post-quench values of $h$ and $\gamma$.
The alignment coefficients involving $h$ or $\gamma$ and the normalized MVD are therefore undefined there.

\subsection{Geometric quantities}
\label{sec:results_geometry}
We examine the MVD, its normalized counterpart, and the alignment coefficient $\rho_{\gamma t}$.
The MVD and its normalized counterpart are evaluated from the four-dimensional metric at each sampled point, characterizing the local geometric volume and the independence of the four tangent directions, respectively.

With $h$ and $\beta$ fixed, the scan over $\gamma$ and $t$ samples a two-dimensional surface of the information manifold, whose line element is
\begin{align}
    ds^2 = g_{\gamma\gamma}\,d\gamma^2
         + 2g_{\gamma t}\,d\gamma\,dt
         + g_{tt}\,dt^2.
\end{align}
The only off-diagonal metric component on this surface is $g_{\gamma t}$, which motivates examining its normalized coefficient $\rho_{\gamma t}$.

\begin{figure}[t]
    \centering
    \includegraphics[width=\columnwidth]{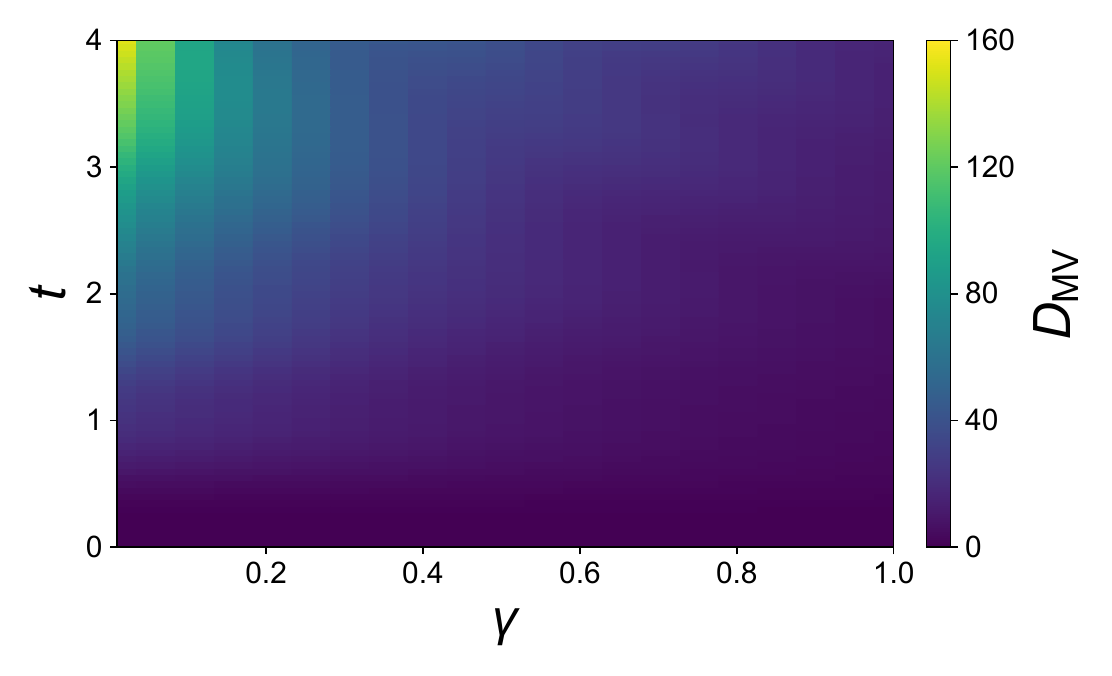}
    \caption{The MVD in the $\gamma$--$t$ plane.}
    \label{fig:mvd}
\end{figure}

Figure\,\ref{fig:mvd} shows the MVD evaluated in the $\gamma$--$t$ plane.
The MVD increases overall with increasing $t$ and decreases with increasing $\gamma$.
This behavior indicates that the local geometric volume generated by the four tangent directions grows during the non-equilibrium evolution.

\begin{figure}[t]
    \centering    \includegraphics[width=\columnwidth]{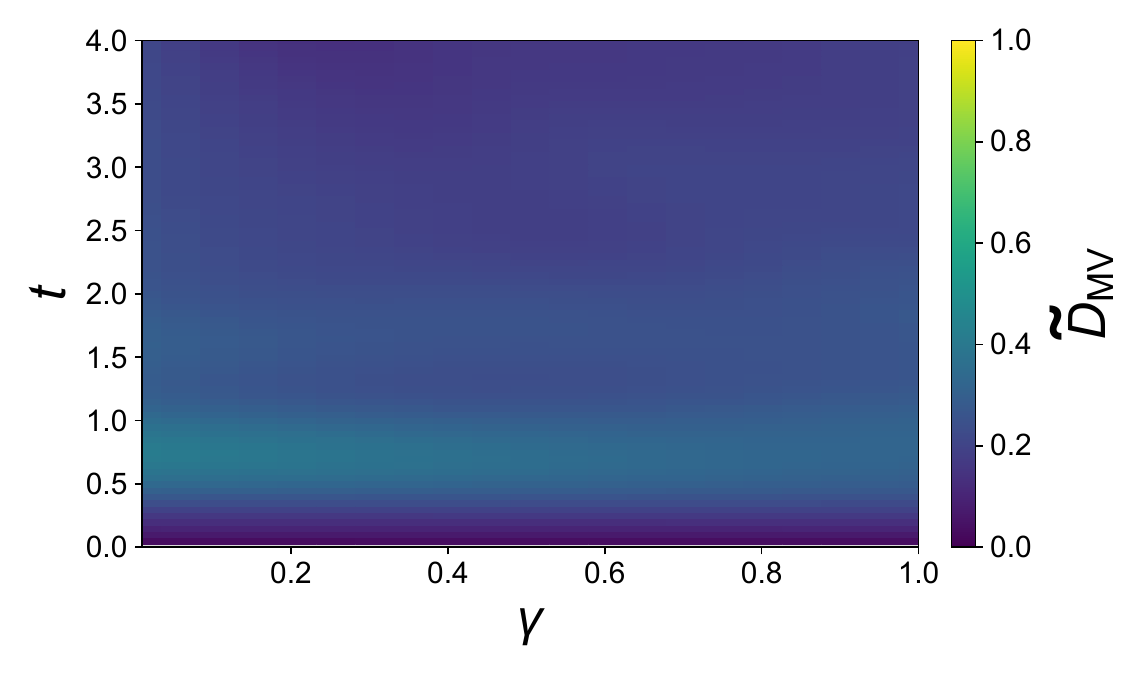}
    \caption{The normalized MVD in the $\gamma$--$t$ plane. Gray marks the undefined values at $t=0$.}
\label{fig:mvd_norm}
\end{figure}

The normalized MVD shows a qualitatively different behavior from that of the MVD. As shown in Fig.\,\ref{fig:mvd_norm}, the normalized MVD is significantly suppressed, indicating that the four tangent directions are not mutually orthogonal.
It reaches a maximum and subsequently decreases overall.
Since $D_{\rm MV}=\widetilde D_{\rm MV}\sqrt{g_{hh}g_{\gamma\gamma}g_{\beta\beta}g_{tt}}$, the increase in $D_{\rm MV}$ in the time interval where $\widetilde D_{\rm MV}$ decreases implies that the product of the diagonal metric components $g_{hh}g_{\gamma\gamma}g_{\beta\beta}g_{tt}$ increases with $t$.


\begin{figure}[t]
    \centering
    \includegraphics[width=\columnwidth]{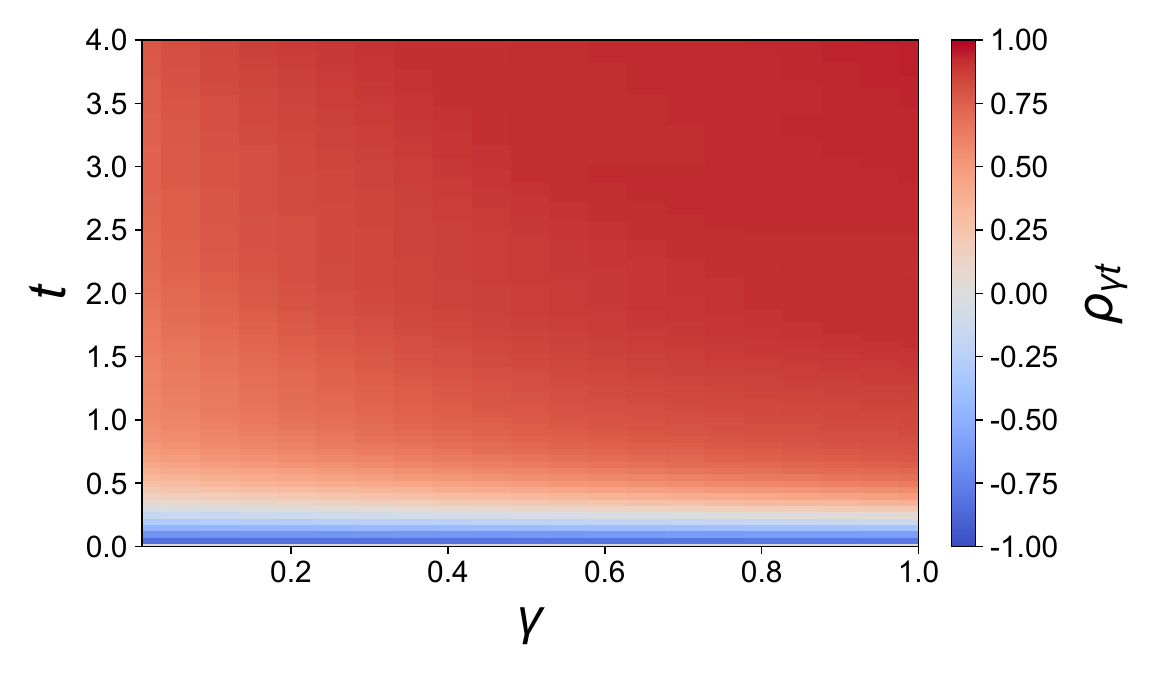}
    \caption{The alignment coefficient ($\rho_{\gamma t}$) in the $\gamma$--$t$ plane.
    Gray marks the undefined values at $t=0$.}
    \label{fig:align}
\end{figure}

The alignment coefficient between $\gamma$ and $t$ is shown in Fig.\,\ref{fig:align}.
The coefficient grows overall with increasing $t$ toward values close to unity, particularly at larger $\gamma$.
This indicates that the tangent vectors $\partial_\gamma \varrho$ and $\partial_t \varrho$ are nearly aligned on the manifold.
Consistent with the strong suppression of the normalized MVD shown in Fig.\,\ref{fig:mvd_norm}, the geometric independence between the $\gamma$ and $t$ directions is reduced.

\subsection{Eigenspace return and spreading}
\label{sec:results_eigenspace}
\begin{figure*}[t]
    \centering
    \begin{minipage}{0.48\textwidth}
        \centering
        (a)\\
        \includegraphics[width=\textwidth]{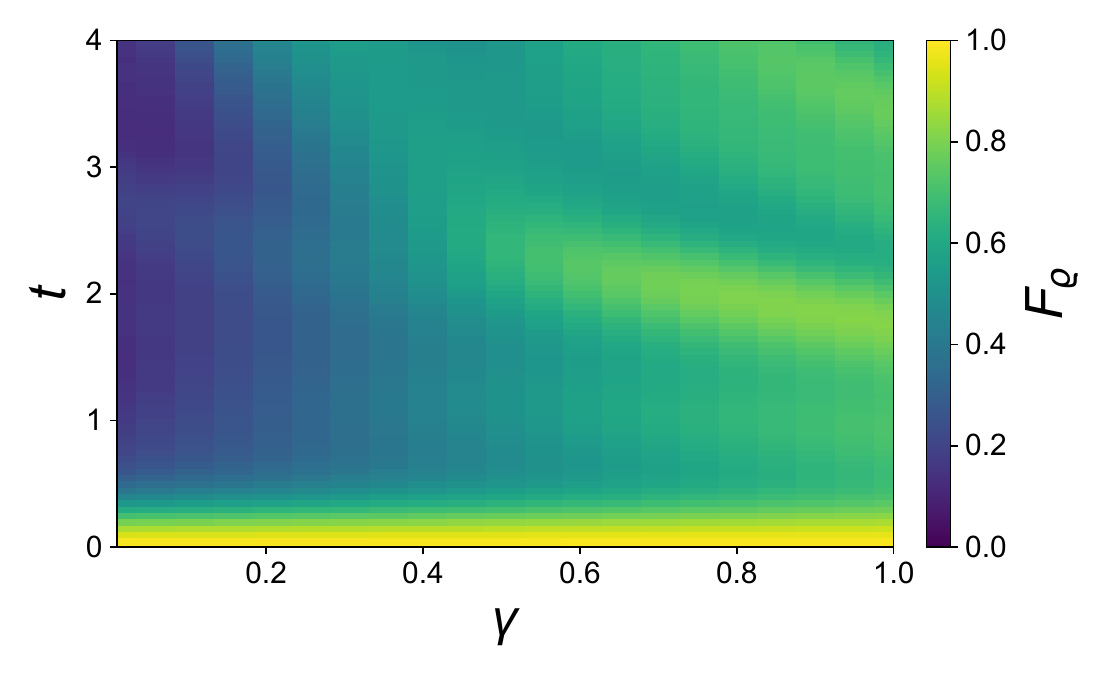}
    \end{minipage}\hfill
    \begin{minipage}{0.48\textwidth}
        \centering
        (b)\\
        \includegraphics[width=\textwidth]{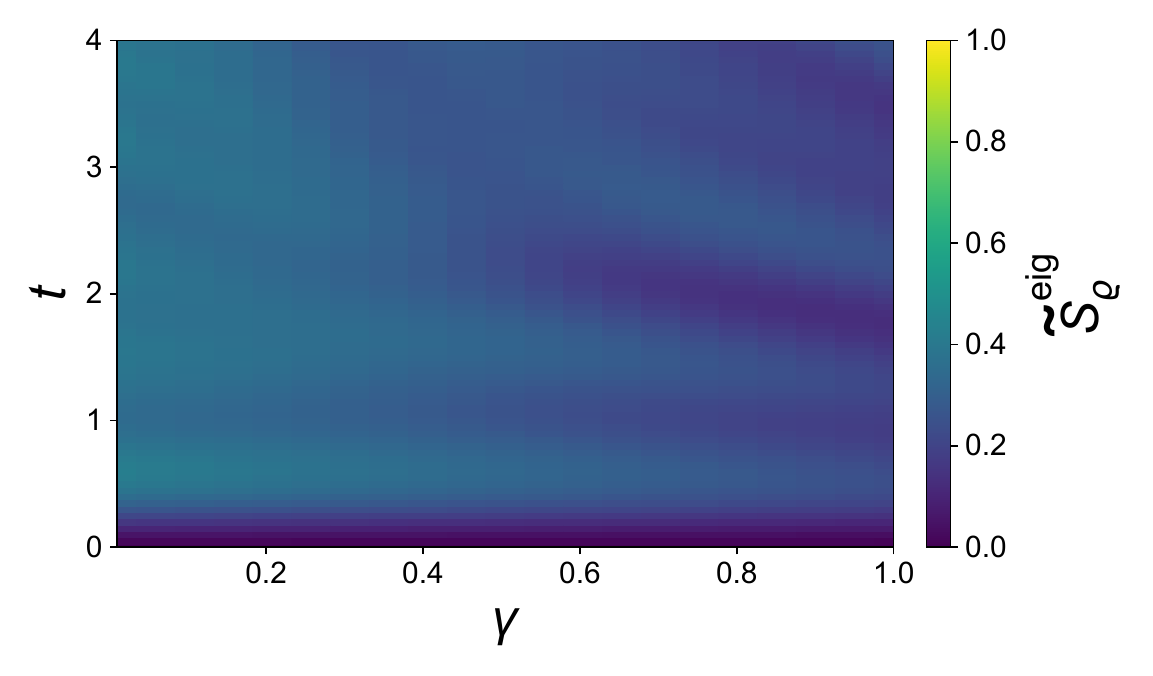}
    \end{minipage}
    \caption{The weighted eigenspace fidelity $F_\varrho$ in panel (a) and the normalized eigenspace entropy $\widetilde S^{\rm eig}_\varrho$ in panel (b), in the $\gamma$--$t$ plane.}
    \label{fig:map_eigenspace}
\end{figure*}

For comparison with the geometric quantities, we examine eigenspace return and spreading under the same conditions.
Figure~\ref{fig:map_eigenspace} shows $F_\varrho$ and $\widetilde S^{\rm eig}_\varrho$ in panels (a) and (b), respectively, on the same $\gamma$--$t$ grid as the geometric heatmaps.
At the initial time, the eigenspace overlap matrix satisfies $M_{mn}^{(\varrho)}(0)=\delta_{mn}$, which implies $F_{\varrho}(0)=1$ and $\widetilde S_{\varrho}^{\rm eig}(0)=0$.
The weighted eigenspace fidelity $F_{\varrho}$ starts from unity and initially decreases as the density-matrix eigenspace progressively loses memory of its initial structure.
Concurrently, $\widetilde S_{\varrho}^{\rm eig}$ increases, indicating that the density-matrix eigenvectors become distributed over a broader region of Hilbert space.
The two quantities therefore provide measures of return and spreading; $F_{\varrho}$ probes the survival of the initial eigenspace structure, whereas $\widetilde S_{\varrho}^{\rm eig}$ quantifies the degree of eigenspace mixing.
Subsequent oscillations show partial returns and renewed spreading rather than a monotonic loss of the initial overlap.
At every sampled time in $0<t\leq4$, $\gamma=1$ gives larger $F_\varrho$ and smaller $\widetilde S_\varrho^{\rm eig}$ than $\gamma=0.01$.
Thus, for these two quenches, increasing $\gamma$ preserves more overlap with the initial eigenvectors and reduces spreading over the initial basis.

These heatmaps can now be compared directly with Figs.~\ref{fig:mvd}--\ref{fig:align}.
While $D_{\rm MV}$ grows overall, $\widetilde S_\varrho^{\rm eig}$ repeatedly increases and decreases. Growth of the local metric volume therefore does not imply continuously increasing spreading over the initial basis.
The maximum of $\widetilde D_{\rm MV}$ and its subsequent decrease likewise do not reproduce the repeated spreading and partial returns seen in the eigenvector overlaps.
Also, $\rho_{\gamma t}$ reaches values closer to one at $\gamma=1$, although $F_\varrho$ is larger and $\widetilde S_\varrho^{\rm eig}$ is smaller there than at $\gamma=0.01$.
The geometric quantities are determined by infinitesimal changes of the state at each point of the information manifold, whereas the eigenspace return and spreading reflect changes accumulated over a finite time.
A correspondence between these two types of quantities is therefore not guaranteed by their definitions, and the heatmaps over $0\le t\le4$ do not show an apparent correspondence.

\subsection{Correlations of late-time averages}
\label{sec:results_correlations}
The heatmaps over $0\le t\le4$ in Secs.~\ref{sec:results_geometry} and \ref{sec:results_eigenspace} do not show an apparent correspondence between the geometric quantities shown there and the eigenspace return and spreading.
In this subsection, we examine whether such a correspondence appears in the $\gamma$ dependence of their typical values at late times.
For this purpose, we compare the late-time averages of $g_{tt}$, $\rho_{h\gamma}$, $\rho_{ht}$, $\rho_{\gamma t}$, and $\widetilde D_{\rm MV}$ with those of $F_\varrho$, $\widetilde S_\varrho^{\rm eig}$, and $M_\varrho$ by computing Pearson coefficients across the quenches with different values of $\gamma$.

To obtain the late-time averages, the time evolution is computed up to $t=320$, beyond the range $0\le t\le4$ used in Secs.~\ref{sec:results_geometry} and \ref{sec:results_eigenspace}, and the average over $160\leq t\leq320$ is defined for each $\gamma$ as
\begin{align}
   \overline X(\gamma) &= \frac{1}{160}\int_{160}^{320} X(\gamma,t)\,dt.
   \label{eq:late_mean}
\end{align}
Averages over this interval are useful for comparing quenches when the curves have settled to approximately constant values or fluctuate around approximately steady levels.
As shown in Appendix~\ref{app:long}, this behavior holds for $\rho_{h\gamma}$, $\rho_{ht}$, $\rho_{\gamma t}$, $\widetilde D_{\rm MV}$, $F_\varrho$, $\widetilde S_\varrho^{\rm eig}$, and $M_\varrho$, while $g_{tt}$ is constant throughout each evolution but depends on $\gamma$.
Here, $\sqrt{g_{tt}}$ represents the speed of quantum-state evolution in the QFI metric, which we refer to as the QFI speed~\cite{Anandan:1990fq,Taddei:2012xnb,Deffner:2017cxz}.
Accordingly, $g_{tt}$ represents the squared QFI speed, which is used in the correlation analysis below.
For each fixed post-quench Hamiltonian, $g_{tt}$ is independent of time because the evolution is generated by a time-independent Hamiltonian.
In contrast, $g_{hh}$, $g_{h\gamma}$, $g_{ht}$, $g_{\gamma\gamma}$, $g_{\gamma t}$, and $D_{\rm MV}$ continue to increase or decrease, making their averages depend on how late the interval is placed, and are therefore omitted from the comparison.
The alignment coefficients involving $\beta$ vanish, as shown in Appendix~\ref{app:long}, so all three nonvanishing alignment coefficients $\rho_{h\gamma}$, $\rho_{ht}$, and $\rho_{\gamma t}$ are included.
Although $M_\varrho$ is determined by $\widetilde S_\varrho^{\rm eig}$ at each instant, their relation is nonlinear. Averaging $M_\varrho$ can therefore give different correlations from averaging $\widetilde S_\varrho^{\rm eig}$.
For each pair of a geometric quantity and one of $F_\varrho$, $\widetilde S_\varrho^{\rm eig}$, and $M_\varrho$, the Pearson coefficient is computed from 21 pairs of averages, one pair for each value of $\gamma$.

\begin{figure}[t]
    \centering
    \includegraphics[width=\columnwidth]{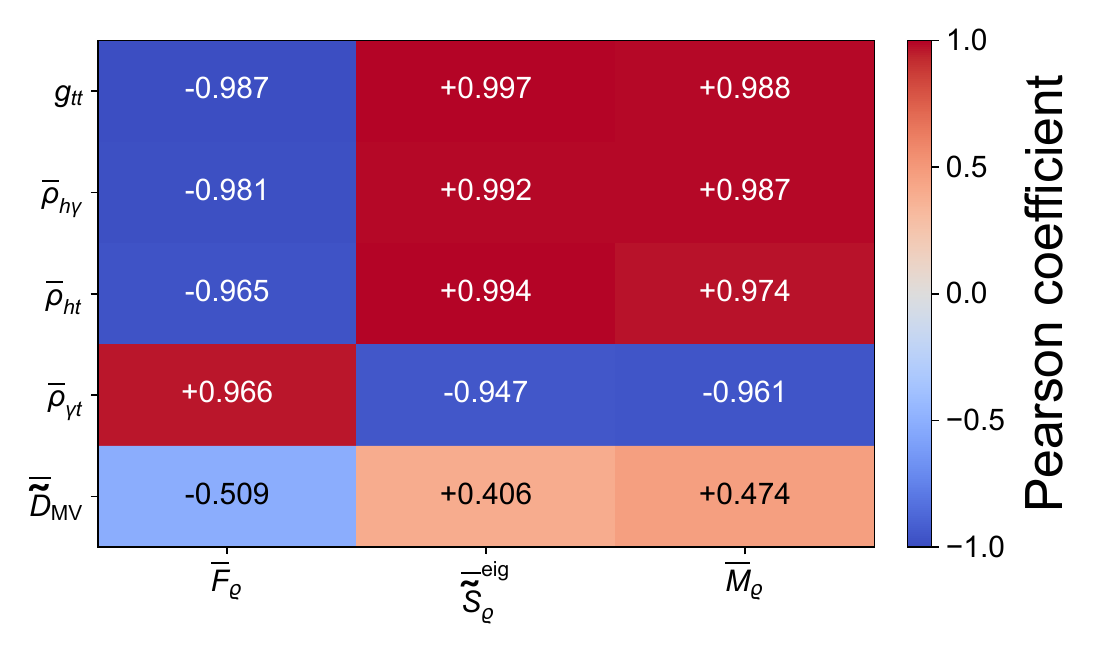}
    \caption{Pearson coefficients between the late-time averages of the five geometric quantities indicated in the rows and those of $F_\varrho$, $\widetilde S_\varrho^{\rm eig}$, and $M_\varrho$ indicated in the columns.
    Each coefficient compares $21$ pairs of averages over $160 \leq t \leq 320$, one pair per $\gamma$. Since $g_{tt}$ is independent of time, $\overline g_{tt}=g_{tt}$.}
    \label{fig:stationary_pearson_heatmap}
\end{figure}

Figure~\ref{fig:stationary_pearson_heatmap} shows that $g_{tt}$ has correlation coefficients with magnitudes exceeding $0.98$ with the averages of $F_\varrho$, $\widetilde S_\varrho^{\rm eig}$, and $M_\varrho$, negative for $F_\varrho$ and positive for $\widetilde S_\varrho^{\rm eig}$ and $M_\varrho$.
Thus, quenches with larger QFI speed have less overlap with the initial eigenvectors on average and spread over more initial basis states.
The averages of $\rho_{h\gamma}$ and $\rho_{ht}$ show the same pattern, with magnitudes of the coefficients exceeding $0.96$.
Larger mean values of either alignment are therefore associated with less return and more spreading in this scan. 
The average of $\rho_{\gamma t}$ shows the opposite pattern, with magnitudes of the coefficients exceeding $0.94$, positive for $F_\varrho$ and negative for $\widetilde S_\varrho^{\rm eig}$ and $M_\varrho$.
Quenches in which the $\gamma$ and $t$ directions are more closely aligned on average have more overlap with the initial eigenvectors and spread less.
For the average of $\widetilde D_{\rm MV}$, the magnitudes of the corresponding coefficients do not exceed $0.51$. Its variation with $\gamma$ is therefore less closely related, in the sense of Pearson correlation, to any of the three averages.
The correlations with the average of $M_\varrho$ have the same signs as those with the average of $\widetilde S_\varrho^{\rm eig}$ and are likewise strong for $g_{tt}$ and the three alignments and weaker for $\widetilde D_{\rm MV}$.

Therefore, although the heatmaps over $0\le t\le4$ do not show an apparent correspondence, strong correlations with the eigenspace return and spreading appear in the $\gamma$ dependence of the late-time averages of $g_{tt}$ and the three alignment coefficients, whereas the correlations are weak for $\widetilde D_{\rm MV}$.

\section{Summary}
\label{sec:summary}
We have investigated how the QFI metric, with real time included as a coordinate, reflects the dynamics of density-matrix eigenspaces.
As a test case, quenches from a thermal state are considered in a one-dimensional transverse-field Ising chain, where a next-nearest-neighbor coupling $\gamma$ breaks integrability. The Hamiltonian parameters, the inverse temperature, and real time are treated as coordinates of the information manifold.
The geometric quantities derived from the QFI metric have been compared with the return of the propagated eigenvectors to their initial directions and with their spreading in the initial basis, which are characterized by the weighted eigenspace fidelity and the normalized eigenspace entropy, respectively.

In the $\gamma$--$t$ plane, the MVD increases overall with time, whereas the normalized MVD reaches a maximum and subsequently decreases, and the alignment coefficient $\rho_{\gamma t}$ grows toward values close to unity.
The weighted eigenspace fidelity and the normalized eigenspace entropy show partial returns and renewed spreading.
The heatmaps over $0\le t\le4$ do not show an apparent correspondence between the geometric quantities, which are determined by infinitesimal changes of the state, and the eigenspace return and spreading, which reflect changes accumulated over a finite time.

The late-time averages have then been compared across $\gamma$.
A larger QFI speed is strongly associated with lower mean return and higher mean spreading, as are larger mean values of $\rho_{h\gamma}$ and $\rho_{ht}$, whereas the mean value of $\rho_{\gamma t}$ shows the opposite correlations.
The normalized MVD has weaker correlations with both quantities.
The normalized mixing measure gives correlations with the same signs as those of the normalized eigenspace entropy.
These correlations concern the coupling dependence of averages over a common late-time window at fixed initial state and system size.

Comparing the geometric quantities and the eigenspace return and spreading with diagnostics of operator spreading, such as the out-of-time-order correlator~\cite{Nahum:2017yvy,Swingle:2018ekw}, would clarify whether these quantities probe aspects of state-space reorganization that are complementary to operator spreading.
Whether these correlations persist for other initial states, system sizes, observables, and quench protocols also remains to be examined.

\begin{acknowledgments}
This work is supported by the Japan Society for the Promotion of Science (JSPS) KAKENHI Grant Numbers JP22H05112 and by the National Natural Science Foundation of China (NSFC) under grant numbers W2433010.
\end{acknowledgments}

\appendix
\section{Eigenspace projectors}
\label{sec:EP}
When the density-matrix spectrum contains exact degeneracies, the individual eigenvectors are not uniquely defined.
Indeed, any unitary rotation within a degenerate subspace produces an equally valid set of eigenvectors, implying that the overlap matrix $M^{(\varrho)}_{mn}(t)$ may depend on an arbitrary choice of basis.
To describe eigenspace return and spreading in the presence of degeneracies, we construct projector-based quantities that depend only on the eigenspaces themselves rather than on individual eigenvectors.
For the parameters used in this work, the initial energy spectrum is nondegenerate within the relative tolerance $10^{-12}$, so these quantities reduce to those used in the main text.
Let
\begin{align}
    P^{(\varrho)}_a(t)
    &= \sum_{n\in C_a} | \phi_n^\gamma(t) \rangle \langle \phi_n^\gamma(t) |,
\end{align}
denote the projector onto the eigenspace cluster $C_a$, which consists of eigenstates with the same eigenvalue.
The projector-overlap matrix is then defined as
\begin{align}
    W^{(\varrho)}_{ab}(t)
    &= \frac{{\rm Tr} \left[P^{(\varrho)}_a(0)P^{(\varrho)}_b(t) \right]}
            {{\rm rank}(P^{(\varrho)}_a)} .
\end{align}
The quantity $W^{(\varrho)}_{ab}(t)$ measures how strongly the initial eigenspace $C_a$ overlaps with the evolved eigenspace $C_b$.
Since it depends only on the projectors, it is invariant under arbitrary unitary rotations within each degenerate subspace and therefore provides a basis-independent characterization of eigenspace evolution.
In the nondegenerate limit, the projector-overlap matrix reduces to the eigenvector-overlap matrix as
\begin{align}
    W^{(\varrho)}_{ab}(t) &= |\langle \phi^\gamma_a (0)| \phi^\gamma_b(t) \rangle|^2
               = M_{ab}^{(\varrho)}(t).
\end{align}
Using the projector overlaps in place of $M_{mn}^{(\varrho)}(t)$, we can define projector-based analogues $F_{\rm Proj}$, $\widetilde S_{\rm Proj}$, and $M_{\rm Proj}$ of $F_\varrho$, $\widetilde S_\varrho^{\rm eig}$, and $M_\varrho$.
The definition of the projector-based weighted eigenspace fidelity is
\begin{align}
    F_{\mathrm{Proj}}(t) &= \sum_a q_a W^{(\varrho)}_{aa}(t),
\end{align}
where
\begin{align}
    q_a &= \sum_{n\in C_a} \lambda_n,
\end{align}
is the total statistical weight of the cluster
$C_a$.
The definition of the projector-based eigenspace entropy is
\begin{align}
    S_{\mathrm{Proj}}(t)
    &= \sum_b q_b \left[ -\sum_a T^{(\varrho)}_{ab}(t) \ln T^{(\varrho)}_{ab}(t) \right],
\end{align}
where
\begin{align}
    T^{(\varrho)}_{ab}(t)
    &= \frac{\mathrm{Tr}\!\left[P^{(\varrho)}_a(0)P^{(\varrho)}_b(t)\right]}
            {\mathrm{rank}(P^{(\varrho)}_b)},
\end{align}
is the corresponding column-normalized overlap probability.
The normalized entropy becomes
\begin{align}
    \widetilde S_{\mathrm{Proj}}(t)
    &= \frac{S_{\mathrm{Proj}}(t)}{\ln D},
\end{align}
and the associated normalized mixing measure is
\begin{align}
    M_{\mathrm{Proj}}(t)
    &= \frac{ \exp\left(S_{\mathrm{Proj}}(t)\right)-1}{D-1}.
\end{align}
In the nondegenerate limit, $T^{(\varrho)}_{ab}(t)$ also reduces to $M_{ab}^{(\varrho)}(t)$, and the projector-based fidelity, entropy, and mixing measure reduce to $F_\varrho$, $\widetilde S_\varrho^{\rm eig}$, and $M_\varrho$, respectively.
In the presence of degeneracies, the normalized projector-based entropy and mixing measure need not attain unity because the number of distinct eigenspaces can be smaller than the Hilbert-space dimension.

\section{Late-time evolution}
\label{app:long}
\begin{figure*}[p]
\centering
\noindent\hbox to \textwidth{\includegraphics[width=0.47\textwidth]{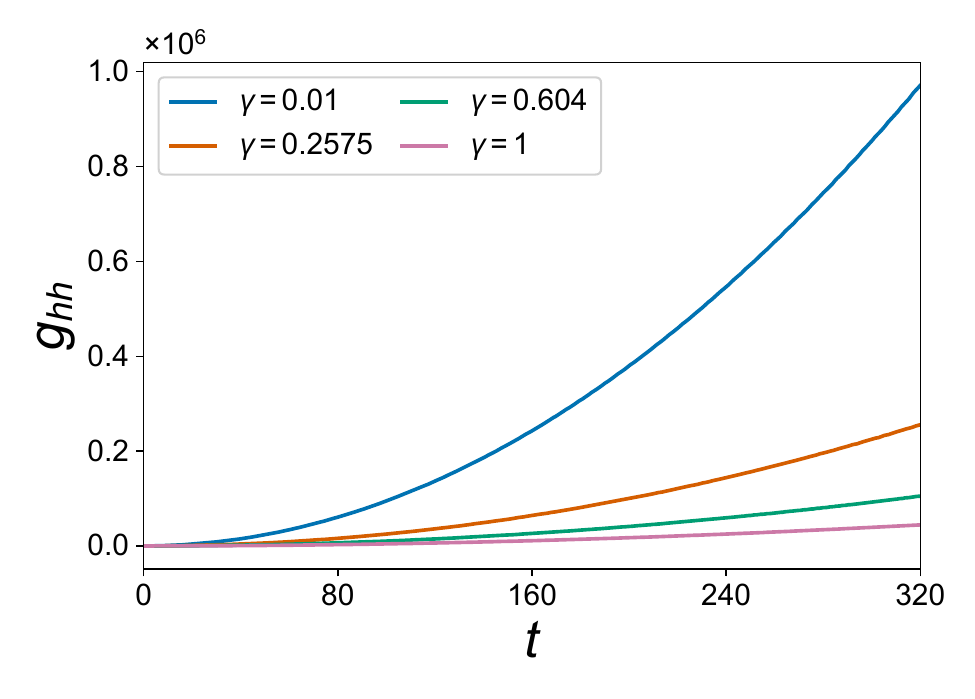}\hfil\includegraphics[width=0.47\textwidth]{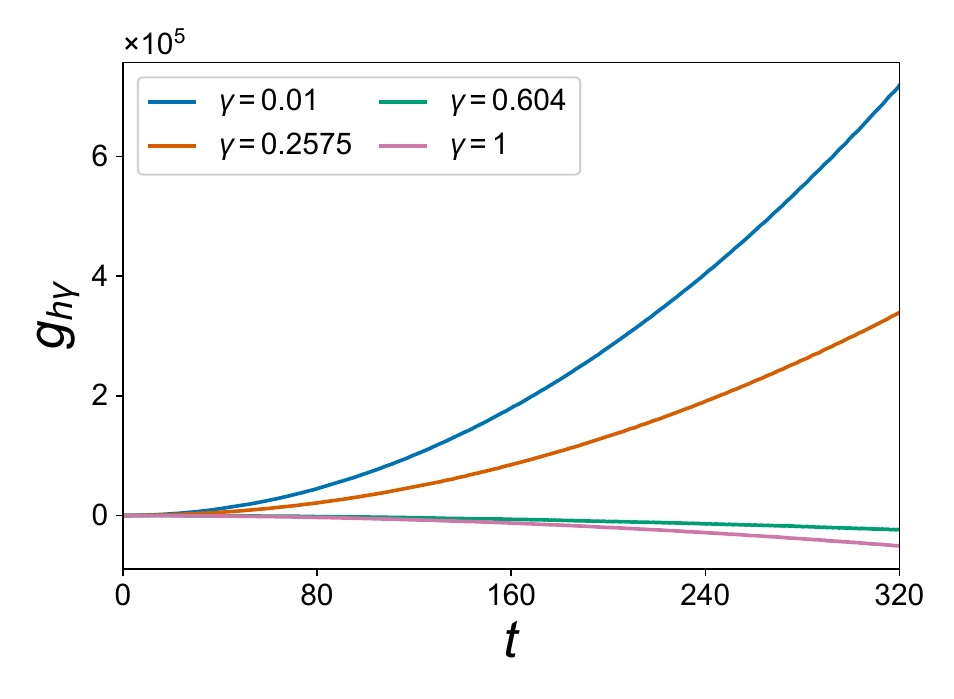}}\par
\noindent\hbox to \textwidth{\includegraphics[width=0.47\textwidth]{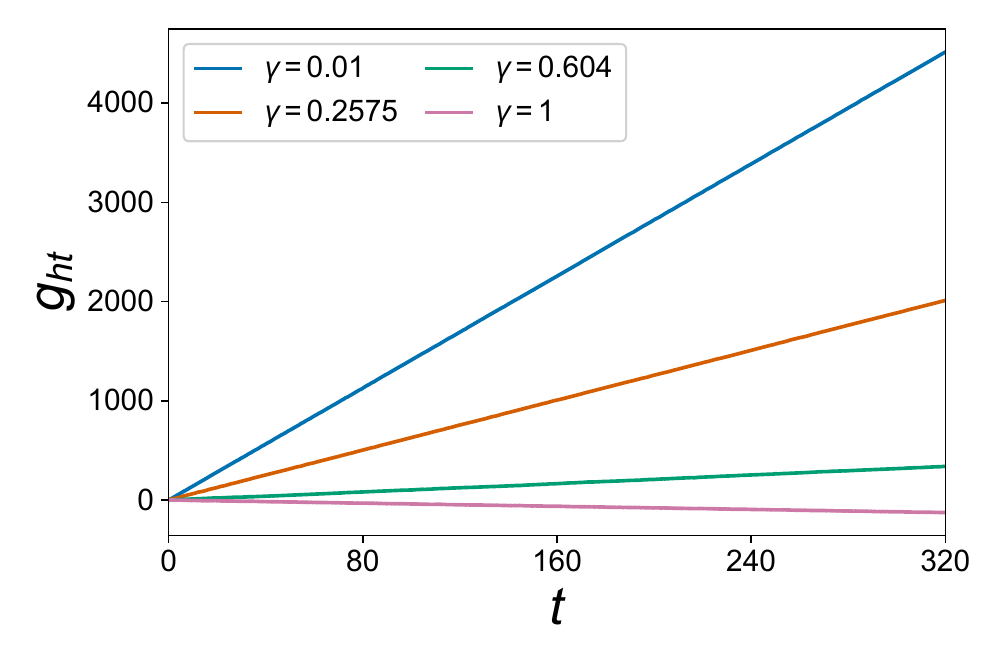}\hfil\includegraphics[width=0.47\textwidth]{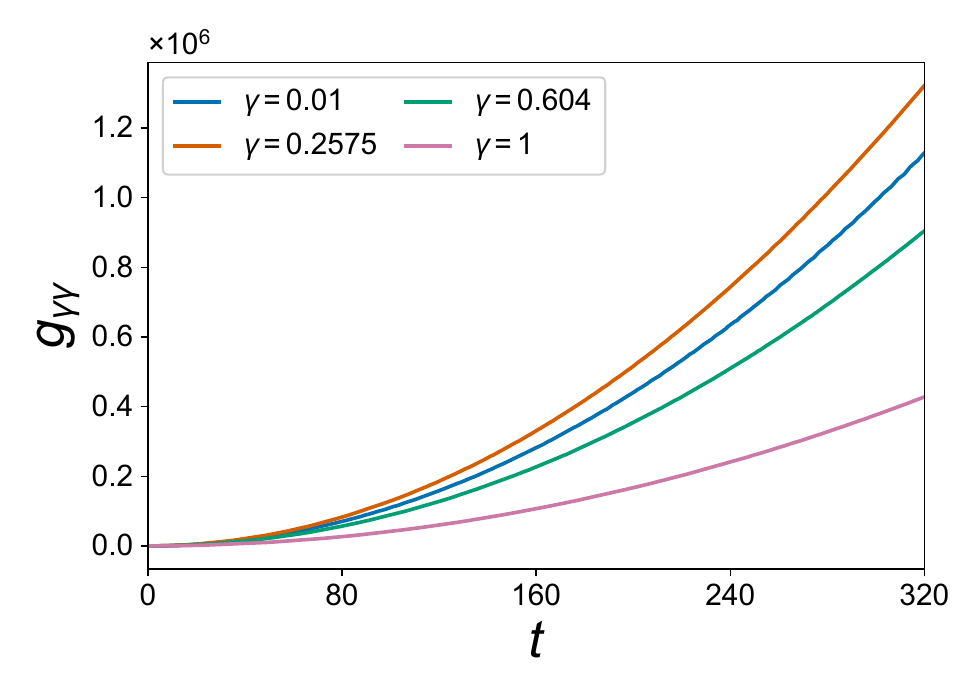}}\par
\noindent\hbox to \textwidth{\includegraphics[width=0.47\textwidth]{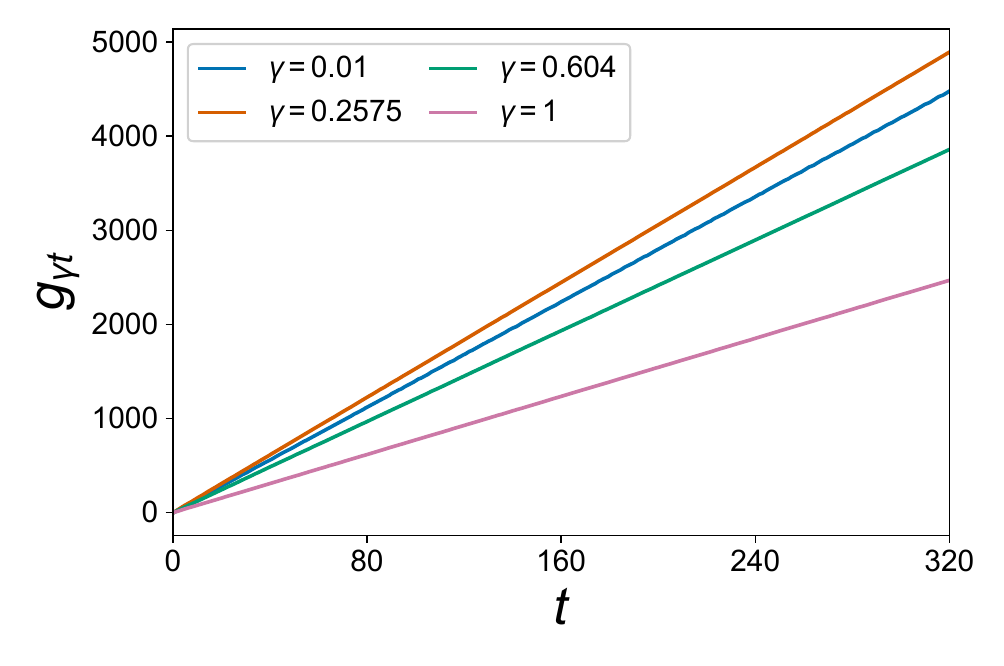}\hfil\includegraphics[width=0.47\textwidth]{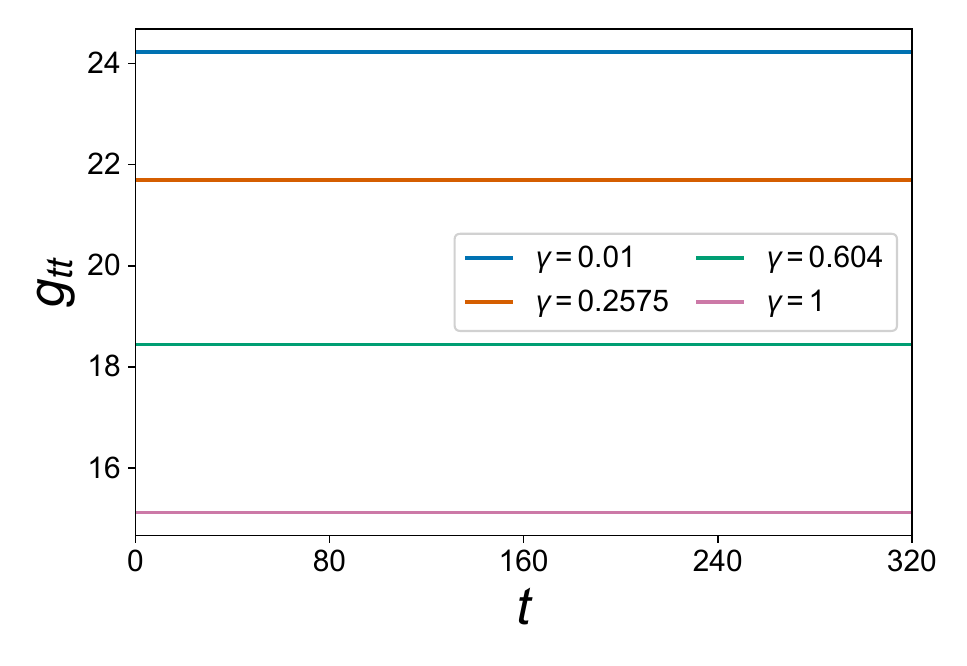}}\par
\noindent\hbox to \textwidth{\includegraphics[width=0.47\textwidth]{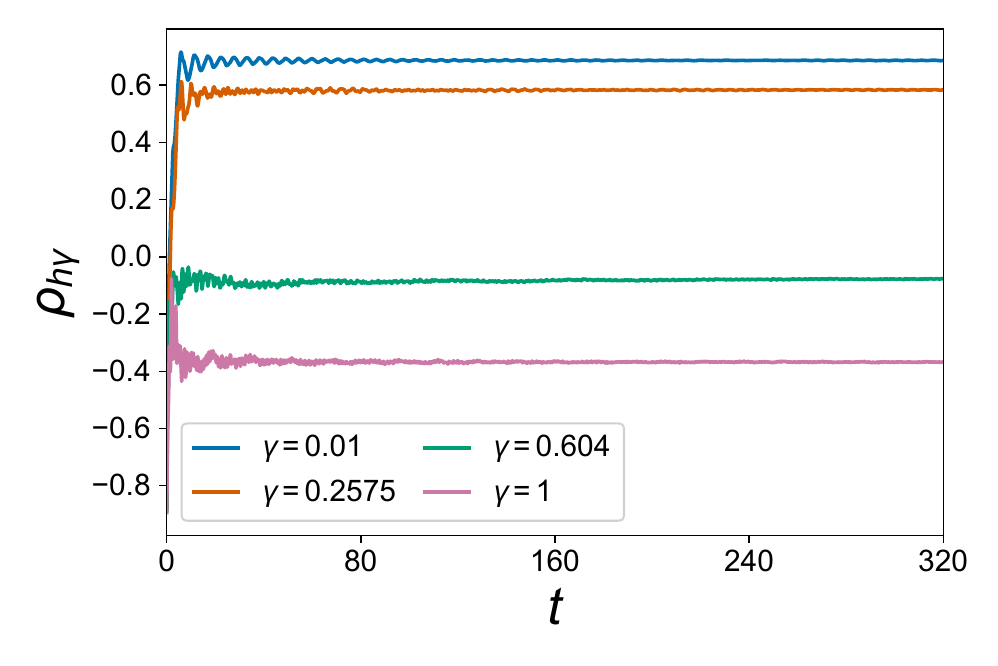}\hfil\includegraphics[width=0.47\textwidth]{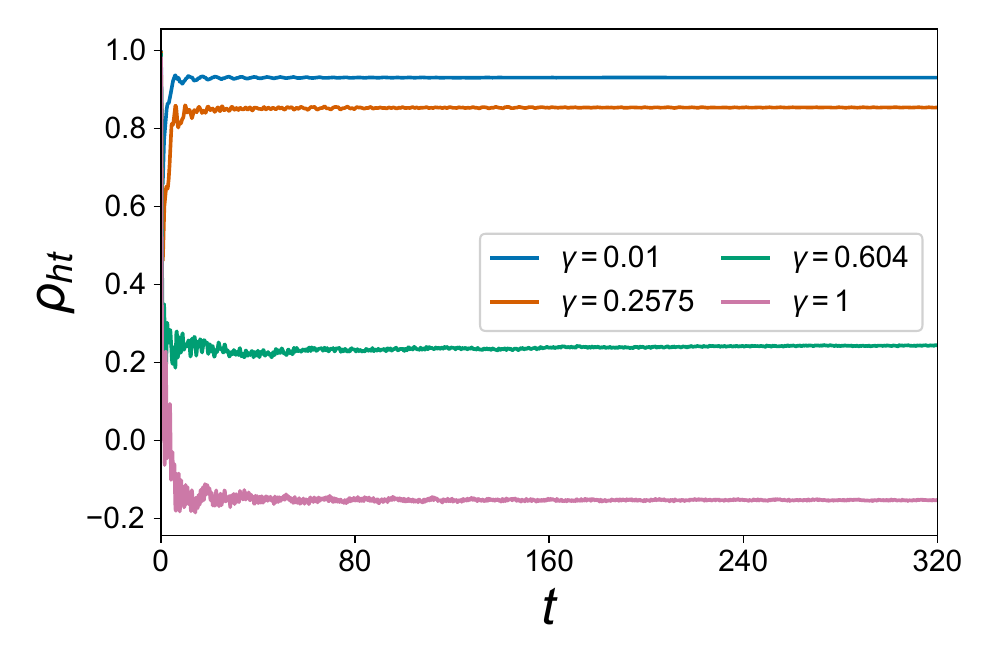}}\par
\caption{Metric components and alignments as functions of time. Blue, vermilion, green, and purple correspond to $\gamma=0.01,0.2575,0.604,1$, respectively.}\label{fig:seriesgroup1}
\end{figure*}

\begin{figure*}[p]
\centering
\noindent\hbox to \textwidth{\includegraphics[width=0.47\textwidth]{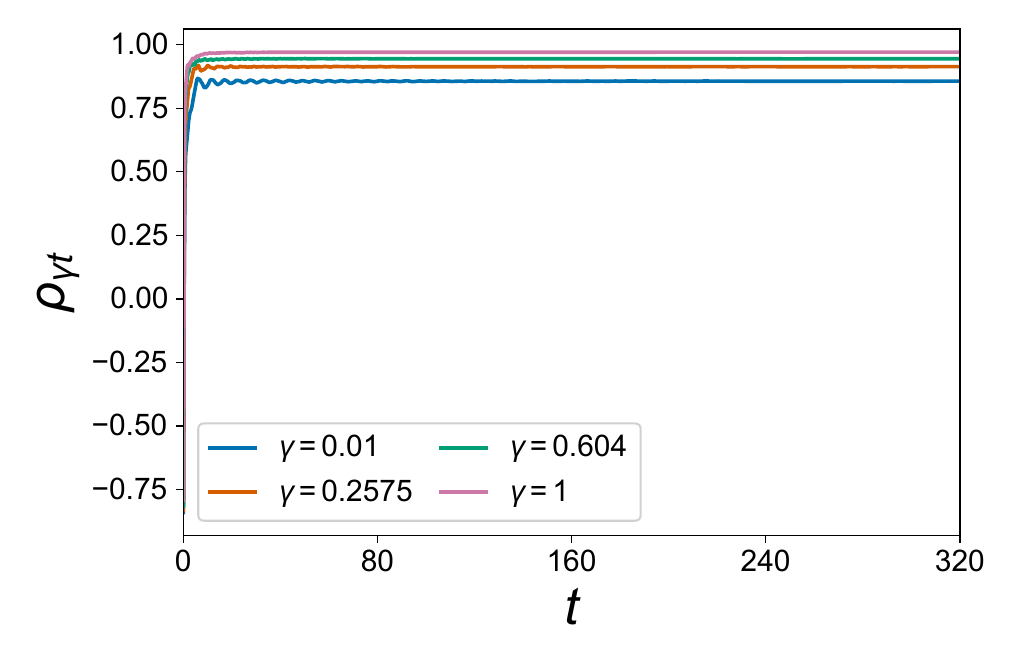}\hfil\includegraphics[width=0.47\textwidth]{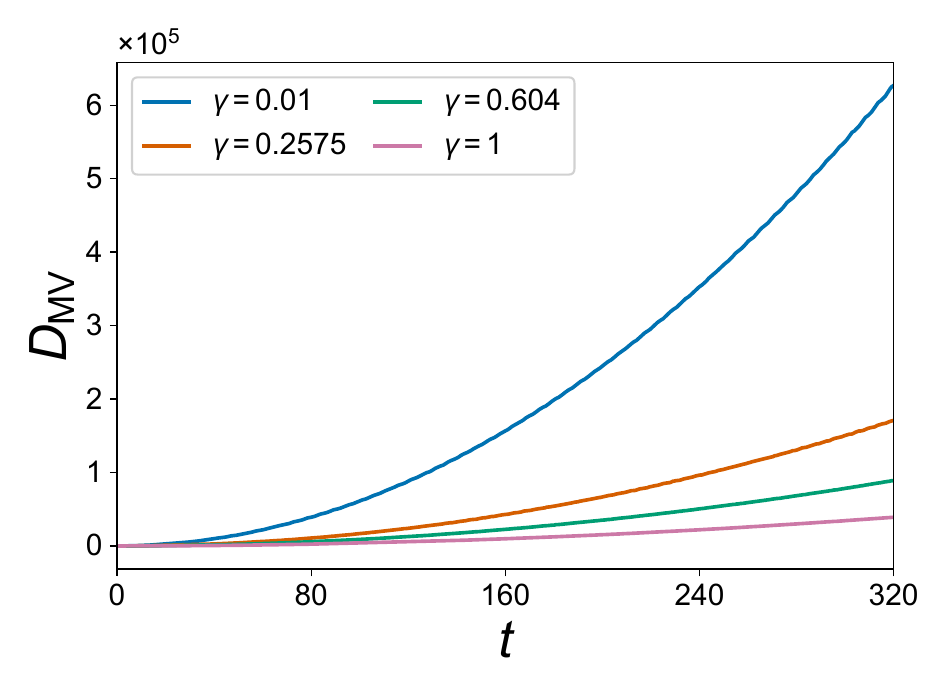}}\par
\noindent\hbox to \textwidth{\includegraphics[width=0.47\textwidth]{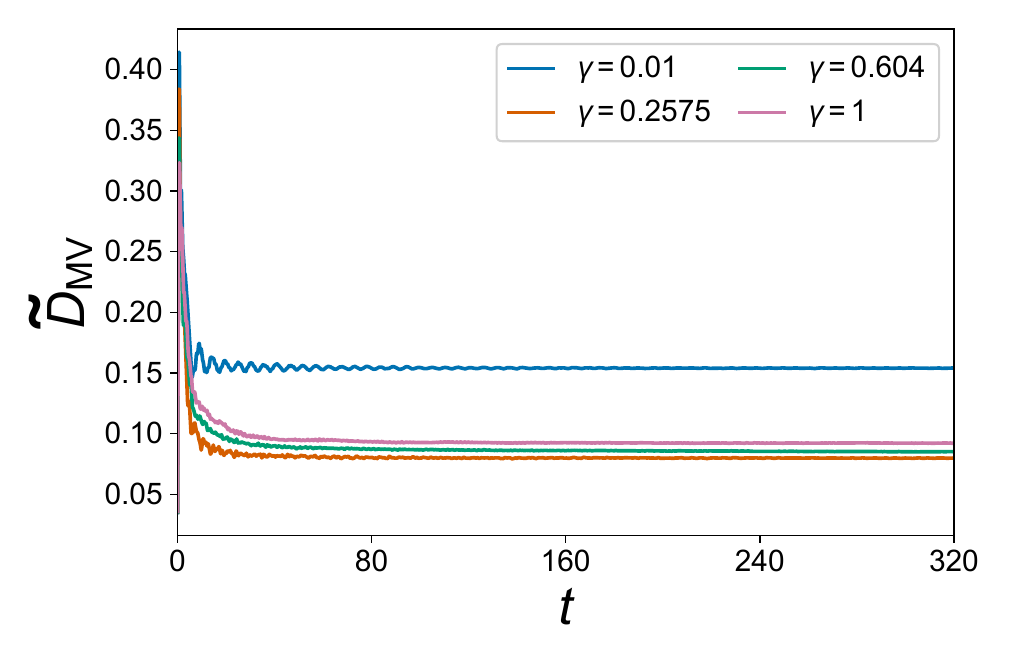}\hfil\includegraphics[width=0.47\textwidth]{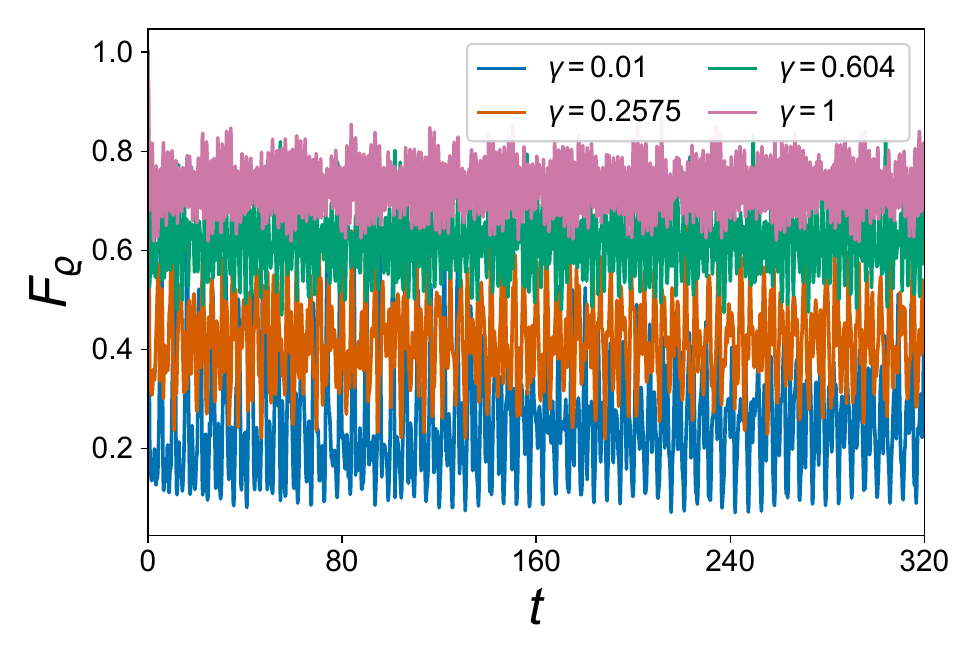}}\par
\noindent\hbox to \textwidth{\includegraphics[width=0.47\textwidth]{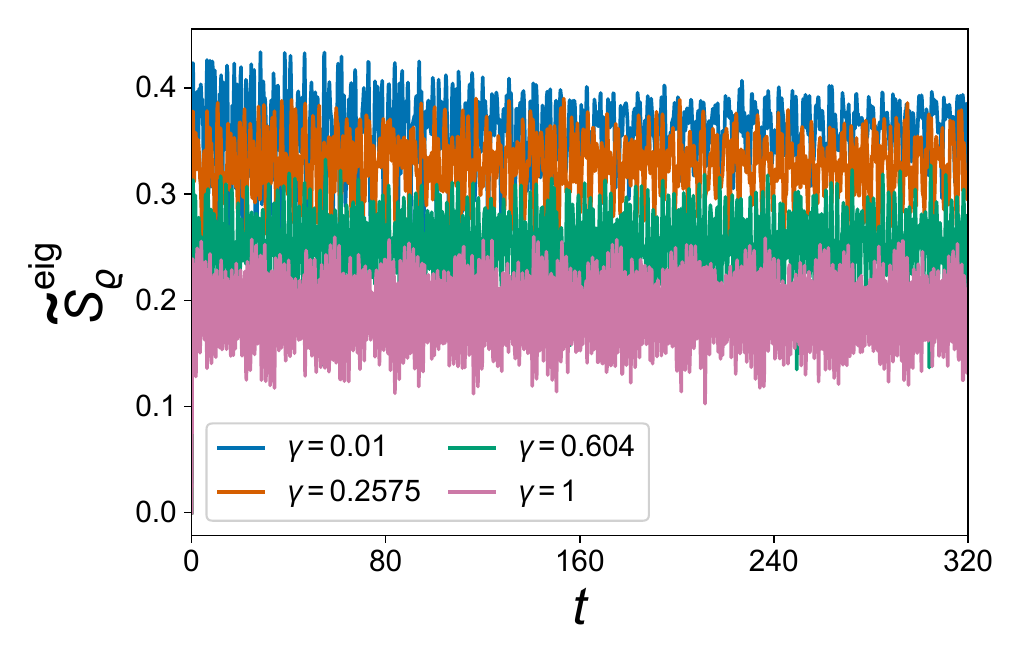}\hfil\includegraphics[width=0.47\textwidth]{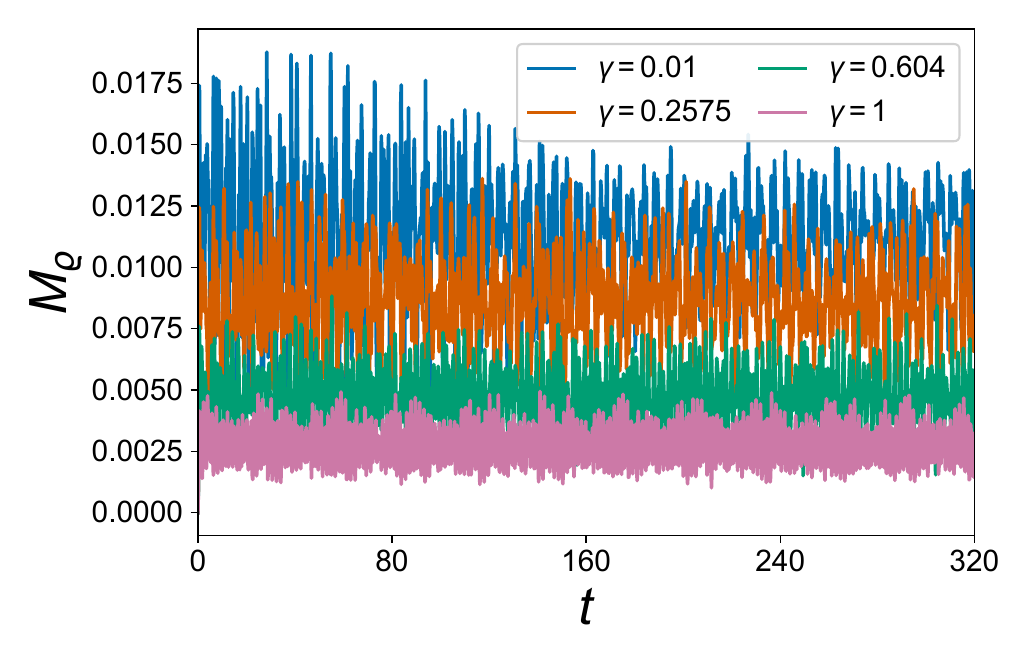}}\par
\caption{Time evolution of $\rho_{\gamma t}$, $D_{\rm MV}$, $\widetilde D_{\rm MV}$, $F_\varrho$, $\widetilde S_\varrho^{\rm eig}$, and $M_\varrho$. Blue, vermilion, green, and purple correspond to $\gamma=0.01,0.2575,0.604,1$, respectively.}\label{fig:seriesgroup2}
\end{figure*}

Figures~\ref{fig:seriesgroup1} and \ref{fig:seriesgroup2} show the evolution up to $t=320$ for $\gamma=0.01$, $0.2575$, $0.604$, and $1$.
The figures show four representative values of $\gamma$, while the correlation analysis uses all 21 values. For each quantity and each $\gamma$, Eq.~(\ref{eq:late_mean}) is evaluated over $160 \le t \le 320$ by trapezoidal integration with time step $0.2$.
The components involving $\beta$ can be obtained directly from the initial Gibbs state. In the propagated eigenbasis, $\partial_\beta\varrho$ is diagonal because changing $\beta$ changes only the initial Gibbs weights.
For $a=h,\gamma,t$, the derivative $\partial_a\varrho$ has zero diagonal: these coordinates change the unitary evolution while the initial Hamiltonian and the Gibbs weights remain fixed. Substitution into Eq.~(\ref{eq:qfi_spectral}) gives
\begin{align}
    g_{\beta a} &=0\quad(a=h,\gamma,t), \nonumber\\
    g_{\beta\beta} &=\langle H_0^2\rangle_\beta-\langle H_0\rangle_\beta^2.
    \label{eq:fixed_beta_components}
\end{align}
Here, $H_0=H(h_i,\gamma_i)$ is the initial Hamiltonian and $\langle A\rangle_\beta={\rm Tr}(\varrho_0 A)$.
This variance is independent of $\gamma$ and $t$ for the fixed initial state used here.
The definition of $\rho_{\mu\nu}$ also gives $\rho_{\beta a}=0$ for $a=h,\gamma,t$ and $\rho_{\mu\mu}=1$ (no sum), wherever the denominators are nonzero.
In contrast, $g_{tt}$ is constant in time but depends on $\gamma$.

Figure~\ref{fig:seriesgroup1} shows that $g_{hh}$, $g_{h\gamma}$, $g_{ht}$, $g_{\gamma\gamma}$, and $g_{\gamma t}$ continue to increase or decrease, whereas $g_{tt}$ is constant and $\rho_{h\gamma}$ and $\rho_{ht}$ approach approximately constant values.
Figure~\ref{fig:seriesgroup2} shows the continued growth of $D_{\rm MV}$ together with the leveling off of $\rho_{\gamma t}$ and $\widetilde D_{\rm MV}$.
In the same figure, $F_\varrho$, $\widetilde S_\varrho^{\rm eig}$, and $M_\varrho$ continue to oscillate around approximately steady levels.
Values of normalized quantities at $t=0$ are omitted when their denominators vanish.

\onecolumngrid
\clearpage
\twocolumngrid

\bibliography{ref.bib}

\end{document}